\documentclass[11pt]{article}
\usepackage[T1]{fontenc}
\usepackage[utf8]{inputenc}
\usepackage[english]{babel}
\usepackage{lmodern,microtype}
\usepackage[margin=1in]{geometry}
\usepackage{amsmath,amssymb,amsthm,mathtools,bm}
\usepackage{array,booktabs,graphicx,caption,tikz,enumitem}
\usepackage{algorithm}
\usepackage[noend]{algpseudocode}
\usepackage[round]{natbib}
\usepackage[hidelinks]{hyperref}
\graphicspath{{figs/}}
\usetikzlibrary{arrows.meta}
\theoremstyle{plain}
\newtheorem{theorem}{Theorem}
\newtheorem{proposition}{Proposition}
\newtheorem{corollary}{Corollary}

\theoremstyle{definition}
\newtheorem{assumption}{Assumption}
\newtheorem{definition}{Definition}
\newtheorem{remark}{Remark}
\newcommand{\R}{\mathbb{R}}
\newcommand{\EE}{\mathbb{E}}
\newcommand{\PP}{\mathbb{P}}
\newcommand{\F}{\mathcal{F}}
\newcommand{\T}{\top}
\newcommand{\I}{\mathbf{1}}
\DeclareMathOperator{\diag}{diag}
\newcommand{\norm}[1]{\lVert #1\rVert}
\newcommand{\abs}[1]{\lvert #1\rvert}
\title{\textbf{What Backtests Cannot See}\\[4pt]\large Transaction Costs, Reach and the Detectability of Indirect Links in Financial Networks}
\author{Marcell Moln\'ar\\ \small Corvinus University of Budapest\\ \small \texttt{marcell.molnar2@stud.uni-corvinus.hu}}
\date{December 2026}
\begin{document}
\maketitle
\begin{abstract}\noindent
Can a backtest show whether indirect links in a financial network are worth trading? We prove a limit for comparisons of risk- and cost-adjusted performance. In a network model with quadratic trading costs, the signal-to-noise ratio of the comparison between a truncated signal and the full one is at most proportional to the square root of the utility lost by truncation. A sharp version covers every trading strategy and identifies the best experiment, a small position in the average state at the end of walks one edge longer than the truncation. The required sample grows geometrically with depth in either case. Coefficient tests of propagation and pricing do not have this problem. In a simulated weak network they detect the second edge in 98 percent of samples after five years. A backtest with known parameters detects it in 7 percent after fifty years. We study stocks, industries, crypto perpetuals, hourly data and stock volatility. Propagation is significant in seven of eight settings. In the seven return settings even the best experiment would need at least ten times the available data. Only in volatility is the second edge clearly priced. There the network improves one-day forecasts beyond a standard benchmark. A test fixed in advance confirms this in pooled data from six other markets, also beyond sector effects, although gains are small and not significant in every market. Return strategies built on the signals show no reliable profit after costs.
\end{abstract}


\section{Introduction}\label{sec:intro}
A common way to judge a new trading signal is to run it next to an old one and compare the results. This paper studies a case in which that habit fails for a reason that can be proved. The case is depth in a network. Shocks to firms spread through production links \citep{acemoglu2012}, and returns of linked firms predict each other \citep{cohen2008,menzly2010,ali2020}. The question is whether links of links add anything. If a shock reaches a second firm tomorrow and a third firm next week, the third firm is predictable today through a path of length two.

The evidence is mixed. \citet{ali2020} link stocks by shared analysts and report that for about half of all stocks, those with low coverage, second-level links dominate direct ones in information content. \citet{sharifkhani2021} trace the echo in industry momentum to feedback loops in trade networks. \citet{wu2027} report that indirect customer links forecast supplier returns in China one and two months ahead. In contrast, \citet{zhang2025} find no clear advantage of multi-hop neighbours when they forecast realised volatility, although direct neighbours help. A researcher who meets a new network would like to know which case applies. The natural reflex is a backtest with and without the longer paths.

We show that this backtest is often unable to answer. When longer paths add little, the two portfolios are nearly the same, so the noise in their difference is small as well. One might hope that both effects cancel. They do not. The gain falls with the square of the difference between the signals, and the noise falls only in proportion to it. The reason is that the full signal is optimal, and small departures from an optimum cost little. This second-order property is well known in economics \citep{akerlof1985}, and \citet{cochrane1989} uses it to explain why tests of consumption theory say little about alternatives with small utility costs. We put it to work for backtests. The signal-to-noise ratio therefore vanishes with the gain, and the required sample grows like the inverse of the utility at stake.

The same model offers a partial way out. How fast the value of further edges decays is governed by one number, which we call the \emph{reach}. It depends on the persistence and the propagation coefficient of the network and on the trading cost. Whether further edges have any value depends in addition on whether the first edge is priced. Both questions can be put to regression coefficients, which use the whole cross-section on every day. Their precision does not fall with depth.

Our contributions are the following. Section~\ref{sec:lit} separates them from known results.
\begin{enumerate}[leftmargin=*,itemsep=2pt]
\item \emph{A limit on backtests.} Theorem~\ref{thm:detect} bounds the signal-to-noise ratio when the realised utility of the full signal is compared with that of a truncated one, and gives a minimum sample length. Theorem~\ref{thm:best} gives a sharp bound over all trading strategies and the experiment that attains it.
\item \emph{A contrast with coefficients.} Proposition~\ref{prop:coef} gives sample lengths for coefficient tests of propagation and of pricing. The ratio of backtest length to coefficient length grows geometrically in depth. A simulation shows the size of the gap.
\item \emph{A depth law and a diagnostic.} Theorem~\ref{thm:cost} and Corollary~\ref{cor:reach} read the known optimal policy on a network. Costs set a discount per step, the discount sets the reach, and the reach sets the rate at which the value of further edges decays. Section~\ref{sec:diag} turns this into a routine that runs before any backtest.
\item \emph{Evidence from eight settings.} We estimate reach for stocks at daily and hourly frequency, industries, crypto perpetuals and volatility. In returns no sample is long enough for a backtest of the second edge. Coefficients find propagation in most settings and a clearly priced second edge only in volatility. A design fixed in advance confirms the gain in volatility forecasts in pooled data from six other markets.
\end{enumerate}

\section{Related work}\label{sec:lit}
\paragraph{Power of backtests.} Sharpe ratios \citep{sharpe1994} are noisy \citep{lo2002}, naive portfolios are hard to beat without very long estimation samples \citep{demiguel2009}, and searching over many strategies makes matters worse \citep{bailey2014,harvey2016}. \citet{gao2026} computes sample lengths for the comparison of correlated strategies and finds that small differences need centuries. \citet{jobson1981} give the classical test and \citet{ledoit2008} a robust one. \citet{kazak2019} show by simulation that tests of out-of-sample differences in certainty equivalents have low power. These results take the size of the difference and the correlation as given. Theorem~\ref{thm:detect} derives a bound on their combined effect from the optimal policy, as a function of the utility at stake. That tests on coefficients can be more powerful than out-of-sample comparisons is also known. \citet{inoue2005} make this point for predictability tests, and \citet{diebold2015} for comparisons of models in general. We quantify it for depth in a network. \citet{campbell2008} express the gain of a mean-variance investor from a predictor through its $R^2$ and the squared Sharpe ratio, which is the static counterpart of the quantities in Theorem~\ref{thm:detect}. The role of the information ratio in Theorem~\ref{thm:best} goes back to \citet{treynor1973} and \citet{gibbons1989}, who show that an added portfolio raises the squared Sharpe ratio by its squared information ratio. \citet{barillas2017} use this to compare factor models, and \citet{detzel2023} do so net of trading costs.

\paragraph{Trading with costs.} Quadratic costs of trading are used by \citet{almgren2001} for execution, and \citet{grinold2006} studies a dynamic portfolio with trading costs and decaying signals. \citet{garleanu2013} show that with quadratic costs one trades part of the way towards a weighted average of future optimal portfolios. Their aim portfolio already contains a matrix resolvent of the signal dynamics. Part (i) of Theorem~\ref{thm:cost} with one regime is a special case. \citet{collin2020} treat regime-switching means, covariances and costs. The separation of forecasting and control in such problems is due to \citet{simon1956}. The loss formula in parts (ii) and (iii) is a completion of squares, which is standard in linear-quadratic control. A formula of the same type is used by \citet{fazel2018} to compare arbitrary linear policies with the optimal one. That utility losses are quadratic in errors of the portfolio is also the basis of the analysis of estimation risk by \citet{kan2007}. \citet{smerlak2026} derives the value of a signal for one asset as half the mean square of a filtered forecast. That paper does not treat statistical detection. We include a proof because the constants are needed later and claim no priority for the policy.

\paragraph{Networks and predictability.} Cross-stock predictability goes back to \citet{lo1990}, and industry momentum to \citet{moskowitz1999}. Later work uses economic links, learned graphs \citep{pu2023} and lead-lag matrices \citep{bennett2022,li2025}. Our statistical model is a version of the network autoregression of \citet{zhu2017}, and \citet{knight2020} allow separate coefficients for neighbours at different distances. \citet{mlikota2022} writes impulse responses at each horizon as sums over powers of the network matrix, so the link between horizon and network order is known. We add the investor, whose costs decide how horizons are weighted, and the question of what can be detected. Discounted sums over all walks in a network go back to the status index of \citet{katz1953}, and our reach plays the role of its attenuation factor. Networks of volatility spillovers are measured by \citet{diebold2014}. For volatility and covariance forecasts, network models have been studied by \citet{zhang2025} and \citet{tapia2025}. The former show for 27 Dow Jones stocks that a linear model with direct neighbours beats its counterpart without them. We confirm this for larger panels and add the controls for sectors and the test of the second edge.

\paragraph{Computation.} The full signal is a sum over all paths. Appendix~\ref{app:cch} computes it with a contraction hierarchy \citep{geisberger2012,dibbelt2016}. The ingredients are known. The algebra of path problems is due to \citet{carre1971}, \citet{lehmann1977} and \citet{tarjan1981}. Vertex contraction is Gaussian elimination, chordal graphs need no fill \citep{rose1976}, graphs with small separators need little \citep{lipton1979}, discounted sums on graphs of small treewidth take linear time \citep{asadi2020}, and preprocessing has been separated from queries for random walks with restart \citep{shin2015,jung2017}. Sums over all walks or paths also appear in Gaussian graphical models \citep{malioutov2006} and in the bag-of-paths framework of \citet{francoisse2017}. We add the graph of asset and regime pairs, on which regime beliefs enter only the query.

We searched the literature for results that bound the visibility of network depth in a backtest or derive the depth of a network signal from trading costs. We found none, although such a search cannot be exhaustive.

\section{Model}\label{sec:model}
\subsection{Propagation with regimes}
There are $N$ assets and $K$ regimes. Let $s_t\in\{1,\dots,K\}$ be the regime, $x_t\in\R^N$ an observed signal state, for example a moving average of residual returns, and $R_{t+1}\in\R^N$ the next tradable residual return. Information is $\F_t$, and $\mathcal{G}_t=\F_t\vee\sigma(s_0,\dots,s_t)$ also contains past regimes.

\begin{assumption}\label{as:model}
There are matrices $P\in\R^{K\times K}$, with nonnegative entries and unit row sums, and $\Phi_l,\Theta_l\in\R^{N\times N}$ such that for all $t$ and $l$
\begin{equation}\label{eq:model}
\EE\big[x_{t+1}\I\{s_{t+1}=l\}\mid\mathcal{G}_t\big]=P_{s_tl}\,\Phi_l x_t,
\qquad
\EE\big[R_{t+1}\I\{s_{t+1}=l\}\mid\mathcal{G}_t\big]=P_{s_tl}\,\Theta_l x_t .
\end{equation}
\end{assumption}
The matrix $\Phi_l$ describes how the state propagates in regime $l$, and $\Theta_l$ describes how it is paid. Regime models of this kind follow \citet{hamilton1989}. Assumption~\ref{as:model} holds when the regime is a Markov chain with transition matrix $P$ and shocks have mean zero given the past and the new regime. Nothing else about the shocks is restricted. Let $p_t(k)=\PP(s_t=k\mid\F_t)$ be the filtered regime probabilities and define the \emph{lifted state} $\xi_t=p_t\otimes x_t\in\R^{KN}$, whose block $k$ is $p_t(k)x_t$. The \emph{lifted propagation matrix} $B$ and the \emph{payoff matrix} $\bar\Theta$ have blocks
\begin{equation}\label{eq:lift}
B_{(l),(k)}=P_{kl}\Phi_l,\qquad \bar\Theta_{(k)}=\sum_{l=1}^K P_{kl}\Theta_l .
\end{equation}
We read $B$ as a weighted directed graph on asset and regime pairs. The arc from $(j,k)$ to $(i,l)$ has weight $P_{kl}(\Phi_l)_{ij}$. A walk in this graph is a history in which a shock moves between assets while the market moves between regimes. Figure~\ref{fig:lift} illustrates the lifting and the contraction step used in Appendix~\ref{app:cch}.

The next result is the first-moment recursion of Markov jump linear systems \citep{costa1993,costa2005}, applied to filtered regimes and to a separate payoff equation. We state it for later use.

\begin{proposition}\label{prop:forecast}
Under Assumption~\ref{as:model}, $m_{t,h}=\EE[R_{t+h}\mid\F_t]=\bar\Theta B^{h-1}\xi_t$ for all $h\ge1$. If $\rho(\gamma B)<1$ then
\begin{equation}\label{eq:y}
y_t=\sum_{h\ge1}\gamma^{h-1}m_{t,h}=\bar\Theta\,(I-\gamma B)^{-1}\xi_t .
\end{equation}
\end{proposition}
\begin{proof}
Let $\xi_{t,h}^{(l)}=\EE[x_{t+h}\I\{s_{t+h}=l\}\mid\F_t]$. Then $\xi_{t,0}^{(l)}=p_t(l)x_t$ because $x_t$ is $\F_t$-measurable. Conditioning on $\mathcal{G}_{t+h-1}\supseteq\F_t$ and using \eqref{eq:model},
\[
\xi^{(l)}_{t,h}=\EE\big[P_{s_{t+h-1}l}\Phi_lx_{t+h-1}\mid\F_t\big]=\sum_kP_{kl}\Phi_l\,\xi^{(k)}_{t,h-1},
\]
so $\xi_{t,h}=B\xi_{t,h-1}=B^h\xi_t$. In the same way $\EE[R_{t+h}\mid\F_t]=\sum_{k,l}P_{kl}\Theta_l\xi^{(k)}_{t,h-1}=\bar\Theta B^{h-1}\xi_t$. Summation of the geometric series gives \eqref{eq:y}.
\end{proof}
The entry of $B^{h-1}$ between two vertices is the sum of weights of all walks with $h-1$ steps between them \citep{katz1953,horn2013}. Hence $y_t$ is a sum over all propagation histories, discounted by $\gamma$ per step. The matrix condition $\rho(\gamma B)<1$ concerns the conditional mean only. It allows some $\Phi_l$ to be explosive if the regime is left quickly, as is known for jump systems \citep{costa1993}.

\begin{figure}[t]
\centering
\begin{tikzpicture}[>=Stealth,v/.style={circle,draw,minimum size=6.5mm,inner sep=0pt,font=\small},s/.style={font=\small}]
\begin{scope}
\foreach \n/\x in {a/0,b/1.6,c/3.2}{\node[v] (\n1) at (\x,1.5) {$\n_1$};\node[v,fill=black!12] (\n2) at (\x,0) {$\n_2$};}
\foreach \p/\q in {a/b,b/c}{\draw[->] (\p1)--(\q1);\draw[->] (\p2)--(\q2);\draw[->,black!55] (\p1)--(\q2);\draw[->,black!55] (\p2)--(\q1);}
\foreach \n in {a,b,c}{\draw[->,black!55] (\n1) to[bend right=14] (\n2);\draw[->,black!55] (\n2) to[bend right=14] (\n1);}
\node[s] at (1.6,-.85) {(a) lifted graph, two regimes};
\end{scope}
\begin{scope}[shift={(5.6,0)}]
\node[v] (u) at (0,.2) {$u$};\node[v] (w) at (2.6,.2) {$w$};\node[v,dashed] (x) at (1.3,1.6) {$v$};
\draw[->] (u)--node[left,s]{$A_{vu}$}(x);\draw[->] (x)--node[right,s]{$A_{wv}$}(w);
\draw[->,very thick] (u)--node[below,s]{$A_{wv}A_{vv}^{*}A_{vu}$}(w);
\draw[->] (x) to[out=120,in=60,looseness=5] node[above,s]{$A_{vv}$}(x);
\node[s] at (1.3,-.85) {(b) contraction of $v$};
\end{scope}
\end{tikzpicture}
\caption{Lifted propagation graph and one contraction step. Panel (a) shows three assets $a,b,c$ on a line in two regimes. Some reverse arcs and all loops are omitted. Panel (b) removes the block of an asset $v$ and inserts a shortcut that carries every excursion through $v$.}
\label{fig:lift}
\end{figure}
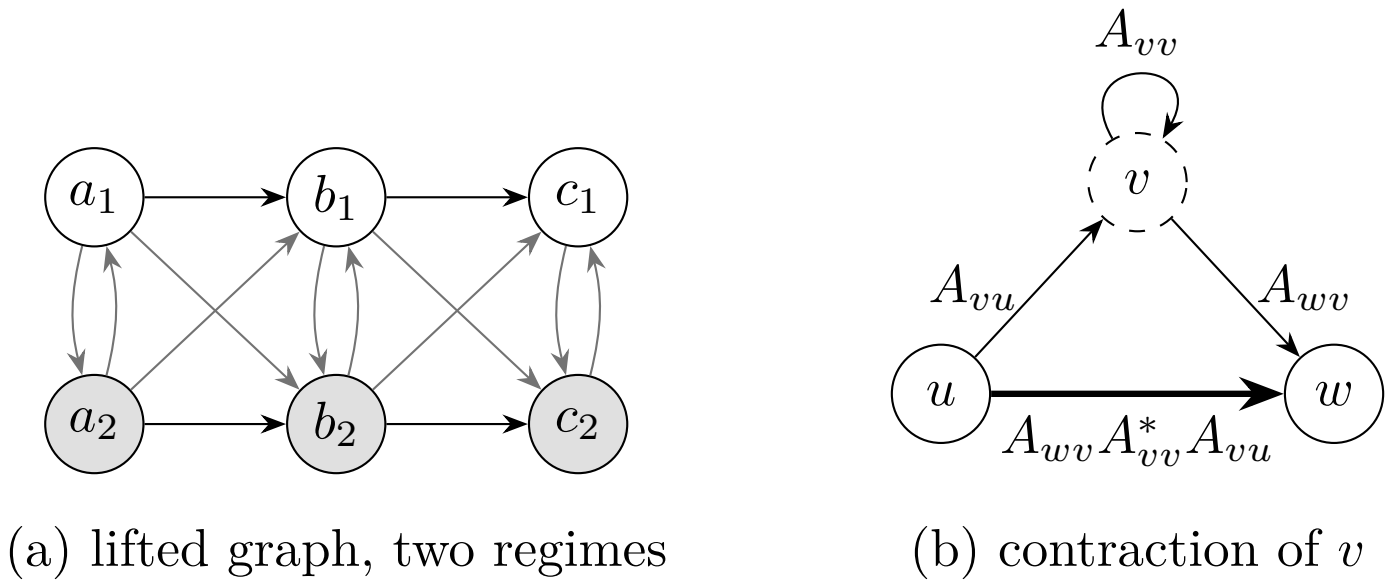

\subsection{Network autoregression}\label{sec:nar}
For estimation we need few parameters. Let $W$ be a row-stochastic matrix supported on the edges of a graph $G$. We set
\begin{equation}\label{eq:nar}
\Phi_l=c_lI+d_lW,\qquad \Theta_l=a_lI+b_lW .
\end{equation}
Here $c_l$ is own persistence, $d_l$ is propagation to neighbours, $a_l$ is own reversal \citep{jegadeesh1990} or momentum \citep{jegadeesh1993}, and $b_l$ is the direct spillover into returns. The model separates two notions of distance. A \emph{step} is a unit of time. An \emph{edge} is a move to a neighbour. A walk with $h$ steps can use any number of edges up to $h$.

With one regime and without discounting the following condition is that of \citet{zhu2017}. Absolute summability of walk weights is the notion of walk-summability of \citet{malioutov2006}.

\begin{proposition}[Mean stability]\label{prop:stab}
Let $\Gamma=\big(P_{kl}(\abs{c_l}+\abs{d_l})\big)_{k,l}$. If $\gamma\rho(\Gamma)<1$, then $\rho(\gamma B)<1$, and the series of absolute walk weights converges.
\end{proposition}
\begin{proof}
Let $\abs{B}$ be the entrywise absolute value and $\I_N$ the vector of ones. Since $W\I_N=\I_N$, for any $z\in\R^K$ with nonnegative entries $\abs{B}(z\otimes\I_N)\le(\Gamma^\T z)\otimes\I_N$ entrywise. Iterating with $z=\I_K$ gives $\norm{(\gamma\abs{B})^h}_\infty\le\norm{(\gamma\Gamma^\T)^h}_\infty$, which tends to zero geometrically. The claims follow from $\rho(B)\le\rho(\abs{B})$ \citep[Theorem 8.1.18]{horn2013}.
\end{proof}

\section{Costs price paths}\label{sec:cost}
An investor with initial position $w_{-1}=0$ chooses positions $w_t$, adapted to $\F_t$, to maximise
\begin{equation}\label{eq:obj}
J(w)=\EE\sum_{t\ge0}\delta^t\Big[w_t^\T R_{t+1}-\tfrac{\kappa}{2}w_t^\T\Sigma w_t-\tfrac{\lambda}{2}(w_t-w_{t-1})^\T\Sigma(w_t-w_{t-1})\Big],
\end{equation}
with risk aversion $\kappa>0$, cost $\lambda>0$, discount factor $\delta\in(0,1)$ and positive definite $\Sigma$. Costs proportional to risk follow \citet{garleanu2013}. A policy is admissible if $\sum_t\delta^t\EE\norm{w_t}^2<\infty$. We write $\norm{v}_M^2=v^\T Mv$.

Parts (i) and (iv) of the following theorem are known from \citet{garleanu2013} for one regime, and the method of proof is classical. The form of (ii) and (iii) in terms of signals is what we need below.

\begin{theorem}[Optimal policy and loss]\label{thm:cost}
Let Assumption~\ref{as:model} hold, let $\sum_t\delta^t\EE\norm{x_t}^2<\infty$, and let $q$ be the root in $(0,1)$ of
\begin{equation}\label{eq:q}
\delta\lambda q^2-(\kappa+\lambda+\delta\lambda)q+\lambda=0 .
\end{equation}
Put $\gamma=\delta q$, assume $\rho(\gamma B)<1$, and let $y_t$ be as in \eqref{eq:y}.
\begin{enumerate}[label=(\roman*),leftmargin=*]
\item The unique optimal policy is
\begin{equation}\label{eq:policy}
w_t^\star=q\,w_{t-1}^\star+\tfrac{q}{\lambda}\,\Sigma^{-1}y_t .
\end{equation}
\item Every admissible policy satisfies
\begin{equation}\label{eq:gap}
J(w^\star)-J(w)=\frac{\lambda}{2q}\,\EE\sum_{t\ge0}\delta^t\Big\lVert w_t-qw_{t-1}-\tfrac{q}{\lambda}\Sigma^{-1}y_t\Big\rVert_\Sigma^2 .
\end{equation}
\item If $\hat w$ follows \eqref{eq:policy} with an adapted signal $\hat y_t$ in place of $y_t$, where $\sum_t\delta^t\EE\norm{\hat y_t}^2<\infty$, then
\begin{equation}\label{eq:loss}
\frac{J(w^\star)-J(\hat w)}{J(w^\star)}=\frac{\sum_t\delta^t\EE\norm{y_t-\hat y_t}^2_{\Sigma^{-1}}}{\sum_t\delta^t\EE\norm{y_t}^2_{\Sigma^{-1}}} ,
\end{equation}
provided the denominator is positive.
\item The root $q$, and hence $\gamma$, is strictly increasing in $\lambda/\kappa$, with $\gamma\to0$ as $\lambda/\kappa\to0$ and $\gamma\to\delta$ as $\lambda/\kappa\to\infty$.
\end{enumerate}
\end{theorem}
\begin{proof}
The polynomial in \eqref{eq:q} equals $\lambda>0$ at $0$ and $-\kappa<0$ at $1$, and its product of roots is $1/\delta>1$, so exactly one root lies in $(0,1)$. Put $H=\lambda/q$ and $\alpha=\lambda(1-q)$. Equation \eqref{eq:q} is equivalent to $H=\kappa+\lambda+\delta\alpha$. By Proposition~\ref{prop:forecast} and the tower property,
\begin{equation}\label{eq:yrec}
y_t=m_{t,1}+\gamma\,\EE[y_{t+1}\mid\F_t].
\end{equation}
Define $C_t=\tfrac{q}{2\lambda}\EE[\sum_{u\ge t}\delta^{u-t}\norm{y_u}^2_{\Sigma^{-1}}\mid\F_t]$ and, for an incoming position $v$,
\[
V_t(v)=-\tfrac{\alpha}{2}\norm{v}_\Sigma^2+q\,v^\T y_t+C_t .
\]
For any $\F_t$-measurable $u$, use \eqref{eq:yrec} in the form $m_{t,1}+\delta q\EE[y_{t+1}\mid\F_t]=y_t$ to obtain
\begin{align*}
&u^\T m_{t,1}-\tfrac\kappa2\norm{u}_\Sigma^2-\tfrac\lambda2\norm{u-v}_\Sigma^2+\delta\EE[V_{t+1}(u)\mid\F_t]\\
&\quad=-\tfrac H2\norm{u}_\Sigma^2+u^\T(y_t+\lambda\Sigma v)-\tfrac\lambda2\norm{v}_\Sigma^2+\delta\EE[C_{t+1}\mid\F_t]\\
&\quad=-\tfrac H2\norm{u-qv-\tfrac q\lambda\Sigma^{-1}y_t}_\Sigma^2+\tfrac{1}{2H}\norm{y_t+\lambda\Sigma v}^2_{\Sigma^{-1}}-\tfrac\lambda2\norm{v}_\Sigma^2+\delta\EE[C_{t+1}\mid\F_t].
\end{align*}
Since $1/H=q/\lambda$, expanding the second square gives $\tfrac{q}{2\lambda}\norm{y_t}^2_{\Sigma^{-1}}+q\,v^\T y_t-\tfrac{\lambda(1-q)}{2}\norm{v}^2_\Sigma$, so the last three terms add up to $V_t(v)$. Therefore the one-period payoff satisfies
\[
\EE[\text{payoff}_t\mid\F_t]+\delta\EE[V_{t+1}(w_t)\mid\F_t]=V_t(w_{t-1})-\tfrac{\lambda}{2q}\norm{w_t-qw_{t-1}-\tfrac q\lambda\Sigma^{-1}y_t}^2_\Sigma .
\]
Multiply by $\delta^t$, take expectations and sum from $0$ to $T$. The boundary term $\delta^{T+1}\EE V_{T+1}(w_T)$ vanishes as $T\to\infty$, because $\norm{y_t}\le L\norm{x_t}$ for a constant $L$, so that $\sum_t\delta^t\EE\norm{y_t}^2<\infty$, and because $w$ is admissible. This yields
$J(w)=V_0(0)-\tfrac{\lambda}{2q}\EE\sum_t\delta^t\norm{\cdot}^2_\Sigma$, which is (ii) once we note that \eqref{eq:policy} is admissible. It is, because $w^\star$ is a geometric filter of $y$ with rate $q\sqrt\delta<1$ in the weighted norm. Part (i) follows. For (iii), $V_0(0)=\EE C_0=\tfrac{q}{2\lambda}\sum_t\delta^t\EE\norm{y_t}^2_{\Sigma^{-1}}$, while \eqref{eq:gap} for $\hat w$ equals $\tfrac{\lambda}{2q}\tfrac{q^2}{\lambda^2}\sum_t\delta^t\EE\norm{y_t-\hat y_t}^2_{\Sigma^{-1}}$. For (iv), divide \eqref{eq:q} by $\lambda$ and put $\nu=\kappa/\lambda$. The left side is strictly decreasing in $\nu$ at every $q>0$ and strictly decreasing in $q$ at the smaller root, so the root strictly decreases in $\nu$. The limits are immediate, since $\nu=0$ gives $(\delta q-1)(q-1)=0$.
\end{proof}

Three consequences deserve emphasis. First, a walk with $h$ steps enters the position with weight $\gamma^{h-1}$. Without costs only the first step counts. With large costs every step counts almost equally. Second, the \emph{same} signal $y_t$ serves every investor with the same cost ratio, whatever the scale of positions. Third, part (iii) needs no portfolio simulation. The loss from truncating the network at any depth is a ratio of two quadratic forms in the signal.

Under \eqref{eq:nar} the sum can be organised by edges instead of steps. Let $\bar a=Pa$, $\bar b=Pb$, $C=\gamma\diag(c)P^\T$, $D=\gamma\diag(d)P^\T$, $M=(I-C)^{-1}$ and $E=MD$.

\begin{corollary}[Edge expansion and reach]\label{cor:reach}
Under \eqref{eq:nar} and $\gamma\rho(\Gamma)<1$,
\begin{equation}\label{eq:edges}
y_t=\sum_{j\ge0}\varphi_j(p_t)\,W^jx_t,\qquad
\varphi_j(p)=\bar a^\T E^jMp+\I\{j\ge1\}\,\bar b^\T E^{j-1}Mp .
\end{equation}
The weights decay at the rate $\eta(\gamma)=\rho(E)<1$. For $K=1$, $\abs{c}<1$ and $d\ge0$,
\begin{equation}\label{eq:eta}
\eta(\gamma)=\frac{\gamma d}{1-\gamma c},\qquad \varphi_j=\frac{(a\eta+b)\eta^{j-1}}{1-\gamma c}\quad(j\ge1),
\end{equation}
and for $c\ge0$ the reach is bounded for every cost level by the ceiling $\bar\eta=d/(1-c)$.
\end{corollary}
\begin{proof}
In the Kronecker order used above, $\gamma B=C\otimes I+D\otimes W$. Factor $I-\gamma B=(M^{-1}\otimes I)(I-E\otimes W)$, expand the inverse of the second factor, and multiply by $\bar\Theta=\bar a^\T\otimes I+\bar b^\T\otimes W$. The expansion is absolutely convergent by Proposition~\ref{prop:stab}, since regrouping walks by their number of edges does not change an absolutely convergent sum. Convergence for every row-stochastic $W$, including $W=I$, gives $\rho(E)<1$. The case $K=1$ is direct substitution, and $\gamma d/(1-\gamma c)$ is increasing in $\gamma\in(0,1)$ when $c\ge0$.
\end{proof}

\begin{definition}
The \emph{reach} of the network at discount $\gamma$ is $\eta(\gamma)$. The \emph{depth loss} $\ell_J(\gamma)$ is the ratio in \eqref{eq:loss} when $\hat y_t$ keeps the terms $j\le J$ of \eqref{eq:edges}.
\end{definition}
For $K=1$ and $0\le d$, the terms beyond $J\ge1$ are bounded by $\norm{y_t-\hat y_t}_\infty\le\abs{a\eta+b}\,\eta^{J}\norm{x_t}_\infty/\{(1-\gamma c)(1-\eta)\}$, so $\ell_J$ is at most of order $\eta^{2J}$. The weights carry the factor $a\eta+b$, which we write as $\psi$. If $\psi=0$, edges beyond the first have no value however large the reach is. Reach therefore governs the decay of depth, and $\psi$ its level. 

\begin{figure}[t]
\centering\includegraphics[width=\linewidth]{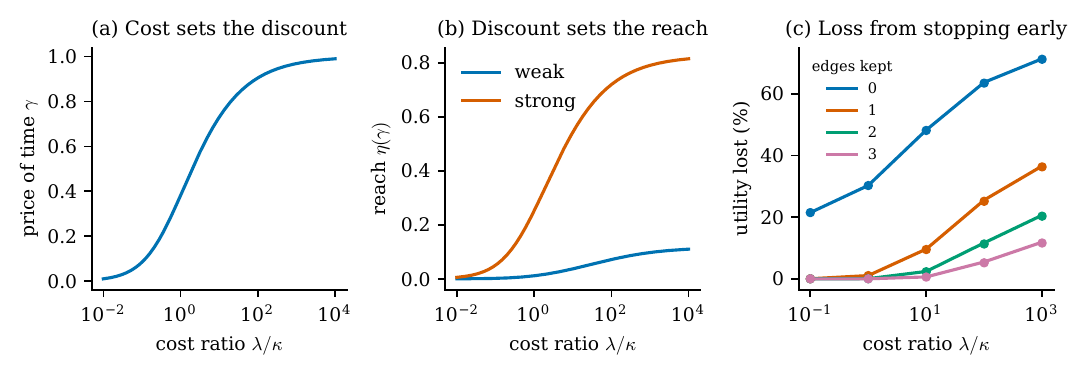}
\caption{From costs to depth. Panel (a) plots $\gamma$ from \eqref{eq:q} with $\delta\to1$. Panel (b) plots the reach for the weak and strong designs of Appendix~\ref{app:sim}. Panel (c) plots the utility lost in the strong design when the signal keeps only a given number of edges. Lines are the prediction \eqref{eq:loss} and dots are simulated policies.}
\label{fig:cost}
\end{figure}

Figure~\ref{fig:cost} shows the chain from cost to discount, from discount to reach, and from reach to utility for the two parameter sets used in Appendix~\ref{app:sim}.

\section{What a backtest can see}\label{sec:detect}
\subsection{The visibility bound}
Suppose an analyst runs the full signal and a truncated one side by side and compares realised utility, that is, profit net of risk and trading costs. The gain is small when the reach is small, but so is the noise, because the two portfolios are nearly the same. The next result shows which effect wins. We use the long-run average version of \eqref{eq:obj}, in which $\delta=1$ and $\gamma=q$.

Two kinds of news move the comparison. Returns differ from their forecast, and the signal itself is revised. We collect both in the \emph{value shock}
\begin{equation}\label{eq:zeta}
\zeta_{t+1}=R_{t+1}-m_{t,1}+q\,\big(y_{t+1}-\EE[y_{t+1}\mid\F_t]\big).
\end{equation}

\begin{theorem}[Visibility of depth]\label{thm:detect}
Let Assumption~\ref{as:model} hold with $(p_t,x_t,R_t)$ stationary and square integrable, let $q$ solve \eqref{eq:q} with $\delta=1$, let $\rho(qB)<1$, and let $\hat y_t$ be an adapted signal that is jointly stationary with $y_t$ and square integrable. Let $w^\star$ and $\hat w$ be the stationary solutions of \eqref{eq:policy} with signals $y$ and $\hat y$. Put $e_t=y_t-\hat y_t$ with $\EE\norm{e_t}^2>0$, $\Delta_t=w^\star_t-\hat w_t$, $\ell=\EE\norm{e_t}^2_{\Sigma^{-1}}/\EE\norm{y_t}^2_{\Sigma^{-1}}$ and $S_1^2=\EE\norm{m_{t,1}}^2_{\Sigma^{-1}}$. Let $D_{t+1}$ be the difference in realised utility in period $t$.
\begin{enumerate}[label=(\roman*),leftmargin=*]
\item There is a stationary sequence $H_t$ such that
\begin{equation}\label{eq:decomp}
D_{t+1}=\tfrac{q}{2\lambda}\norm{e_t}^2_{\Sigma^{-1}}+\Delta_t^\T\zeta_{t+1}+H_t-H_{t+1} .
\end{equation}
The expected gain is $g=\tfrac{q}{2\lambda}\EE\norm{e_t}^2_{\Sigma^{-1}}$, which is the fraction $\ell$ of the utility of the optimal policy.
\item Let $\sigma^2=\EE[(\Delta_t^\T\zeta_{t+1})^2]$ and suppose that $\operatorname{Cov}(\zeta_{t+1}\mid\F_t)\succeq\omega\Sigma$ for a constant $\omega>0$. Then $g/\sigma\le\tfrac{1+q}{2\sqrt\omega}\big(\EE\norm{e_t}^2_{\Sigma^{-1}}\big)^{1/2}$.
\item If in addition $\EE[e_t^\T\Sigma^{-1}e_{t-k}]\ge0$ for all $k\ge1$, then
\begin{equation}\label{eq:snr}
\frac g\sigma\le\frac1{2\sqrt\omega}\Big((1-q^2)\,\EE\norm{e_t}^2_{\Sigma^{-1}}\Big)^{1/2}\le\frac1{2\sqrt\omega}\sqrt{\frac{1+q}{1-q}}\,S_1\sqrt{\ell} .
\end{equation}
\end{enumerate}
\end{theorem}
\begin{proof}
For $\delta=1$ put $V_t(v)=-\tfrac{\lambda(1-q)}2\norm{v}^2_\Sigma+q\,v^\T y_t$. The computation in the proof of Theorem~\ref{thm:cost}, without the term $C_t$, gives for every adapted policy
\[
\EE[\text{payoff}_t\mid\F_t]+\EE[V_{t+1}(w_t)\mid\F_t]=V_t(w_{t-1})+\tfrac{q}{2\lambda}\norm{y_t}^2_{\Sigma^{-1}}-\tfrac{\lambda}{2q}\big\lVert w_t-qw_{t-1}-\tfrac q\lambda\Sigma^{-1}y_t\big\rVert^2_\Sigma .
\]
The realised payoff exceeds its conditional mean by $w_t^\T(R_{t+1}-m_{t,1})$, and $V_{t+1}(w_t)$ exceeds its conditional mean by $q\,w_t^\T(y_{t+1}-\EE[y_{t+1}\mid\F_t])$. Adding both to the identity produces the term $w_t^\T\zeta_{t+1}$. The last norm vanishes for $w^\star$ and equals $\tfrac{q^2}{\lambda^2}\norm{e_t}^2_{\Sigma^{-1}}$ for $\hat w$. The difference of the two identities is \eqref{eq:decomp} with $H_t=V_t(w^\star_{t-1})-V_t(\hat w_{t-1})$. Since $\zeta_{t+1}$ has conditional mean zero and $H_t$ is stationary and integrable, taking expectations proves (i). For (ii), the assumption gives $\sigma^2\ge\omega\EE\norm{\Delta_t}^2_\Sigma$. Subtracting the two policies gives $\Delta_t-q\Delta_{t-1}=\tfrac q\lambda\Sigma^{-1}e_t$. The triangle inequality in $L^2$ and stationarity yield $\tfrac q\lambda(\EE\norm{e_t}^2_{\Sigma^{-1}})^{1/2}\le(1+q)(\EE\norm{\Delta_t}_\Sigma^2)^{1/2}$, and division proves the claim. For (iii), $\Delta_t=\tfrac q\lambda\Sigma^{-1}\sum_{j\ge0}q^je_{t-j}$. Expanding the square and dropping the nonnegative cross terms gives $\EE\norm{\Delta_t}^2_\Sigma\ge\tfrac{q^2}{\lambda^2}\EE\norm{e_t}^2_{\Sigma^{-1}}/(1-q^2)$, which is the first inequality. For the second, $m_{t,h}=\EE[m_{t+h-1,1}\mid\F_t]$, so $\EE\norm{m_{t,h}}^2_{\Sigma^{-1}}\le S_1^2$ by Jensen's inequality and stationarity. Hence $(\EE\norm{y_t}^2_{\Sigma^{-1}})^{1/2}\le\sum_{h\ge1}q^{h-1}S_1=S_1/(1-q)$, and $\EE\norm{e_t}^2_{\Sigma^{-1}}=\ell\,\EE\norm{y_t}^2_{\Sigma^{-1}}$.
\end{proof}

Decompositions of a stationary sequence into a martingale difference and a telescoping term are a standard tool \citep{hall1980}. In sums over long samples the terms $H_t-H_{t+1}$ cancel. What remains besides the gain is the value shock $\Delta_t^\T\zeta_{t+1}$, which is of first order in $e_t$, and the fluctuation of $\norm{e_t}^2$ around its mean, which is of second order and is left out of $\sigma$. The matrix $\Sigma$ is the risk matrix of the objective and need not be the true covariance. The constant $\omega$ measures the difference. If $\Sigma$ is the conditional covariance of returns and signal revisions are uncorrelated with return shocks, then $\operatorname{Cov}(\zeta_{t+1}\mid\F_t)\succeq\Sigma$ and $\omega=1$ is admissible. A negative correlation between the two can lower $\omega$ and make a backtest more informative.

If value shocks are the only noise and $\omega=1$, a one-sided test with size $\alpha$ and power $1-\beta$ needs about $(z_\alpha+z_\beta)^2(\sigma/g)^2$ periods by the usual formula for sample size \citep{cohen1988}. By \eqref{eq:snr} this number is at least
\begin{equation}\label{eq:years}
T_{\min}=\frac{1-q}{1+q}\cdot\frac{4\,(z_\alpha+z_\beta)^2}{S_1^2\,\ell} .
\end{equation}
The constant $S_1$ is the per-period Sharpe ratio, in root mean square, of the best portfolio without costs \citep{gibbons1989}. Take an annualised $S_1$ of two, $q=0.9$ and a loss of half a percent. A test with size five percent and power 80 percent then needs at least 65 years. Since $\ell_J$ is at most of order $\eta^{2J}$, each further edge raises this minimum by about $\eta^{-2}$, which is a factor of one hundred for a reach of $0.1$.

\subsection{No trading comparison does better}\label{sec:best}
Theorem~\ref{thm:detect} concerns the full signal. An analyst could look for a sharper experiment, for example by trading only the part that the simple signal leaves out, or by testing the alpha of an added portfolio. The next result covers every strategy that starts from the truncated one, and it identifies the best.

\begin{theorem}[Sharp bound over all comparisons]\label{thm:best}
Let the assumptions of Theorem~\ref{thm:detect}(ii) hold. Let $w$ be any adapted, stationary and square integrable policy and put $v_t=w_t-\hat w_t$. Let $g(w)$ be the expected difference in realised utility between $w$ and $\hat w$, and let $\sigma(w)^2=\EE[(v_t^\T\zeta_{t+1})^2]$ be the variance of its value shock. Define
\begin{equation}\label{eq:best}
z_t=e_t-q\,\EE[e_{t+1}\mid\F_t].
\end{equation}
Then $g(w)/\sigma(w)\le\omega^{-1/2}\big(\EE\norm{z_t}^2_{\Sigma^{-1}}\big)^{1/2}$ whenever $\sigma(w)>0$. If $\operatorname{Cov}(\zeta_{t+1}\mid\F_t)=\omega\Sigma$, the bound is approached by $w_t=\hat w_t+\theta\,\Sigma^{-1}z_t$ as $\theta\downarrow0$. In the network autoregression with $K=1$, and for the signal that keeps the edges up to $J\ge1$,
\begin{equation}\label{eq:zJ}
z_t=\psi\,\eta^J\,W^{J+1}x_t,\qquad \psi=a\eta+b .
\end{equation}
\end{theorem}
\begin{proof}
Apply the identity in the proof of Theorem~\ref{thm:detect} to $w$ and $\hat w$ and take expectations. With $u_t=v_t-qv_{t-1}$ and $\hat w_t-q\hat w_{t-1}-\tfrac q\lambda\Sigma^{-1}y_t=-\tfrac q\lambda\Sigma^{-1}e_t$ this gives
\[
g(w)=\tfrac{\lambda}{2q}\,\EE\Big[\big\lVert\tfrac q\lambda\Sigma^{-1}e_t\big\rVert^2_\Sigma-\big\lVert u_t-\tfrac q\lambda\Sigma^{-1}e_t\big\rVert_\Sigma^2\Big]=\EE[e_t^\T u_t]-\tfrac{\lambda}{2q}\EE\norm{u_t}_\Sigma^2 .
\]
By stationarity and since $v_t$ is $\F_t$-measurable, $\EE[e_t^\T v_{t-1}]=\EE[e_{t+1}^\T v_t]=\EE[\EE[e_{t+1}\mid\F_t]^\T v_t]$. Hence $g(w)\le\EE[e_t^\T u_t]=\EE[z_t^\T v_t]\le(\EE\norm{z_t}^2_{\Sigma^{-1}})^{1/2}(\EE\norm{v_t}^2_\Sigma)^{1/2}$, while $\sigma(w)\ge\sqrt\omega\,(\EE\norm{v_t}^2_\Sigma)^{1/2}$. This proves the bound. For $v_t=\theta\Sigma^{-1}z_t$ the Cauchy inequality is an equality and the term that was dropped is of order $\theta^2$. For \eqref{eq:zJ}, $e_t=Ax_t$ with $A=\sum_{j>J}\varphi_jW^j$, so $z_t=A\{(1-qc)I-qdW\}x_t$. By \eqref{eq:eta}, $(1-qc)\varphi_{j+1}=qd\,\varphi_j$ for $j\ge1$, so all terms cancel except the first, which is $(1-qc)\varphi_{J+1}W^{J+1}x_t=\psi\eta^JW^{J+1}x_t$.
\end{proof}

In the static case without costs $z_t$ is the forecast that the simple signal leaves out, and the bound is the information ratio of \citet{treynor1973}. The best experiment is thus a small position in the average state at the end of walks with $J+1$ edges, and nothing else. Such walks can return, so this average may include nearer stocks and the stock itself. A test with size $\alpha$ and power $1-\beta$ that relies on any strategy of this kind needs at least $\omega\,(z_\alpha+z_\beta)^2/\EE\norm{z_t}^2_{\Sigma^{-1}}$ periods, again with value shocks as the only noise. By \eqref{eq:zJ} this number grows like $\psi^{-2}\eta^{-2J}$. In a simulation with $30$ assets the best experiment reaches a ratio of $0.170$ per period and the full signal $0.067$, against a bound of $0.212$ in which $\omega$ is set to the smallest eigenvalue. The choice of the experiment therefore matters by a constant factor. The dependence on depth stays.

\subsection{Coefficients do not share the problem}
We now ask how much data the coefficients need. Take one regime, $x_{t+1}=(cI+dW)x_t+\varepsilon_{t+1}$ and $R_{t+1}=(aI+bW)x_t+u_{t+1}$ with $\abs c<1$ and $d\ge0$. The pairs $(\varepsilon_t,u_t)$ are independent over time with mean zero and finite fourth moments, $\operatorname{Cov}(\varepsilon_t)=\sigma^2I$, and $x_t$ is stationary and ergodic. By \eqref{eq:eta} the edges beyond the first have value only if the network propagates shocks, $d\ne0$, and the propagated signal is priced, $\psi=a\eta+b\ne0$.

Parts (i) and (ii) below are standard large-sample theory. They are stated to make the constants comparable with Theorem~\ref{thm:best}.

\begin{proposition}[Sample length for coefficients]\label{prop:coef}
Let $\mathcal I=\sigma^{-2}\min_{\theta\in\R}\EE\norm{Wx_t-\theta x_t}^2>0$, and let $\hat a,\hat b,\hat c,\hat d$ be pooled least-squares estimates.
\begin{enumerate}[label=(\roman*),leftmargin=*]
\item As $T\to\infty$, $\sqrt T(\hat d-d)$ converges in distribution to a normal variable with mean zero and variance $1/\mathcal I$. A one-sided test of $d=0$ with size $\alpha$ and power $1-\beta$ needs about $T_d=(z_\alpha+z_\beta)^2/(d^2\,\mathcal I)$ periods. If $W$ has a zero diagonal, then $\mathcal I\to\norm{W}_F^2/(1-c^2)$ as $d\to0$.
\item The plug-in estimate $\hat\psi$ is asymptotically normal with a variance $v_\psi/T$ that does not depend on $J$. A one-sided test of $\psi=0$ needs about $T_\psi=(z_\alpha+z_\beta)^2v_\psi/\psi^2$ periods.
\item For $J\ge1$ let $T_J=\omega\,(z_\alpha+z_\beta)^2/\{\psi^2\eta^{2J}\,\EE\norm{W^{J+1}x_t}^2_{\Sigma^{-1}}\}$ be the lower bound of Theorem~\ref{thm:best} on the number of periods that any strategy needs to detect the value of the edges beyond $J$. Then $T_J\ge k\,\psi^{-2}\eta^{-2J}$ with a constant $k>0$ that does not depend on $J$, $a$ or $b$.
\end{enumerate}
\end{proposition}
\begin{proof}
The least-squares error for $(c,d)$ is $G_T^{-1}T^{-1}\sum_t(x_t^\T\varepsilon_{t+1},(Wx_t)^\T\varepsilon_{t+1})^\T$, where $G_T$ is the average Gram matrix of the two regressors. By ergodicity $G_T\to G$, its expectation. The sum is a martingale with conditional covariance $\sigma^2$ times the Gram matrix, so the martingale central limit theorem \citep{hall1980} gives the limit covariance $\sigma^2G^{-1}$. Its lower diagonal entry is $\sigma^2$ divided by the Schur complement of $\EE\norm{x_t}^2$ in $G$, which equals $\min_\theta\EE\norm{Wx_t-\theta x_t}^2$. For $d\to0$ the stationary covariance of $x_t$ tends to $\sigma^2I/(1-c^2)$. Then $\EE[x_t^\T Wx_t]$ tends to a multiple of the trace of $W$, which is zero, and $\EE\norm{Wx_t}^2$ tends to $\sigma^2\norm W_F^2/(1-c^2)$. This proves (i). The same argument for the stacked regressions gives joint asymptotic normality of the four estimates, and $\psi$ is a smooth function of them, so the delta method \citep{vandervaart1998} gives (ii). The formula in (iii) is \eqref{eq:zJ}, and $\norm{W^{J+1}x}^2\le N\norm{W^{J+1}x}^2_\infty\le N\norm{x}^2_\infty$ for a row-stochastic $W$ gives the constant.
\end{proof}

Rejecting $d=0$ and $\psi=0$ together is a test of the second edge with size at most $\alpha$ \citep{berger1982}. It needs a sample governed by the smaller of $d^2$ and $\psi^2$, while the backtest needs one governed by the product $\psi^2\eta^{2J}$. This product is why the backtest falls behind. With correlated shocks the variances change and clustered standard errors are needed, but the scaling stays the same.

The comparison has a price. A backtest makes no assumption about how the second edge gets its value. The coefficient route assumes that it comes from iteration of the first. If distant links have a channel of their own, that channel needs its own coefficient, which can again be tested by regression.

\subsection{How large is the gap?}
\begin{figure}[t]
\centering\includegraphics[width=\linewidth]{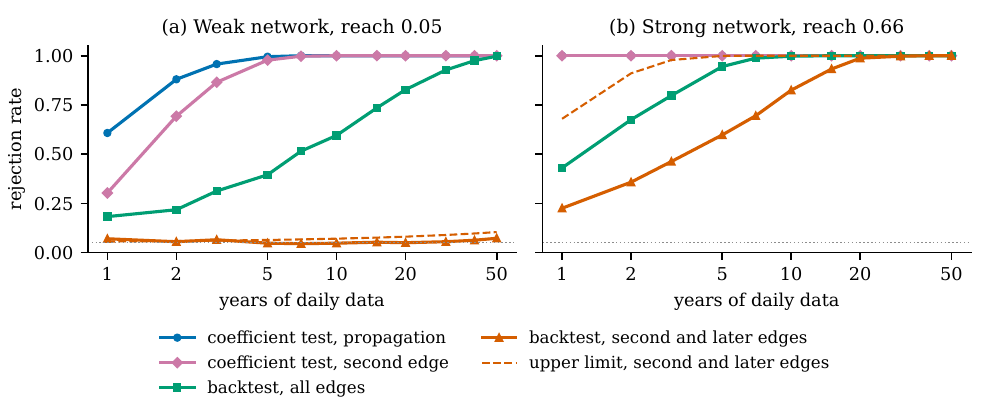}
\caption{Power of coefficient tests and of backtests at size five percent, 400 simulated samples. The dashed line is the largest power that the first bound in \eqref{eq:snr} allows for the second and later edges. The dotted line marks the size.}
\label{fig:power}
\end{figure}

Figure~\ref{fig:power} simulates the tests with $N=100$ assets on a triangulated graph, $q=0.9$ and unit shocks, in 400 samples of up to fifty years. The weak design has $a=-0.02$, $b=0.012$, $c=0.86$ and $d=0.013$, which are rounded averages of the S\&P and FTSE estimates in Section~\ref{sec:emp}. The strong design has $a=b=0.03$, $c=0.35$ and $d=0.5$. The backtest is given the true parameters, which favours it. The coefficient tests estimate everything. Shocks are independent across assets, which favours both sides. These one-regime designs differ from the two-regime designs of Appendix~\ref{app:sim}.

In the weak design the test of propagation rejects in 61 percent of samples after one year and in 88 percent after two. Proposition~\ref{prop:coef} predicts 406 days for 80 percent. The joint test of the second edge rejects in 69 percent of samples after two years and in 98 percent after five. A backtest of all edges against none needs about twenty years for a power of 80 percent. A backtest of the second and later edges stays near its size for decades and rejects in 7 percent of samples after fifty years, where the theorem allows at most 10 percent. In the strong design the second edge becomes visible after about ten years, so the theorem does not say that backtests are useless. It says when they are.

\subsection{A diagnostic before a backtest}\label{sec:diag}
The results suggest the following routine for a proposed network signal.
\begin{enumerate}[leftmargin=*,itemsep=1pt]
\item Regress the next state on the state and its network average, with standard errors robust to clustering \citep{petersen2009} and serial correlation \citep{newey1987}. If $d$ is not significant, there is no evidence of propagation along the graph.
\item Regress the payoff on the same variables, compute $\hat\psi$ and the coefficient of the second edge, $\varphi_2=\psi\eta/(1-\gamma c)$, and test them. If they are not significant, there is no evidence that depth is priced.
\item Compute $\gamma$ from the cost ratio or from the intended trading speed, the reach $\eta(\gamma)$, and the modelled gain $g$ from the fitted signals.
\item Compute the lower bound on the sample for any strategy, $\omega\,(z_\alpha+z_\beta)^2/\EE\norm{z_t}^2_{\Sigma^{-1}}$ with $z_t$ from \eqref{eq:zJ}, where $\omega=1$ under the conditions stated after Theorem~\ref{thm:detect}. If even this exceeds the available sample, no backtest can settle whether depth pays, and a report that depth ``did not help'' carries little information.
\item If it does not, run the best experiment of Theorem~\ref{thm:best} and not the comparison of full strategies. Replace the bound by $(z_\alpha+z_\beta)^2\hat\sigma^2/\hat g^2$, where $\hat\sigma^2$ is the long-run variance of the realised difference.
\end{enumerate}
The same questions arise for graph neural networks such as that of \citet{kipf2017}, where the number of layers plays the role of $J$, although our formulas do not cover nonlinear layers.

\section{Computing the full signal}\label{sec:comp}
The diagnostic needs the sum over all paths, $y_t=\bar\Theta(I-\gamma B)^{-1}\xi_t$, for many dates, costs and graphs. With one regime and small reach a few powers of $W$ suffice. For the general model we use a customisable contraction hierarchy on the lifted graph. Appendix~\ref{app:cch} proves that it is exact, that regime beliefs $p_t$ and states $x_t$ enter only the query, and that triangulated maximally filtered graphs (TMFG) of \citet{massara2017} need no shortcuts. On 200 random graphs our C++ code agrees with dense solutions to within $6\times10^{-15}$, and for $30{,}000$ assets with two regimes a query takes about three milliseconds.

\section{Evidence from eight settings}\label{sec:emp}
\subsection{Data and design}
The study has three stages. Three stock panels serve to develop the method. Five test settings follow a design that we wrote down before computing any forecast, regression or return result on them, when only coverage and data quality had been inspected. Six confirmation markets have a design of their own, described in Section~\ref{sec:conf}. The protocols and a log of deviations are available from the author on request.
\begin{itemize}[leftmargin=*,itemsep=1pt]
\item \emph{Volatility.} Log range-based variance \citep{parkinson1980} of current S\&P 500 members, taken from daily high and low prices \citep{trove2026}. We subtract the trailing 252-day mean and the cross-sectional mean and divide by the trailing standard deviation.
\item \emph{Crypto.} Daily returns of USDT perpetual futures on Binance, delisted contracts included \citep{klines2026}. At each refit we take the 100 most traded contracts.
\item \emph{Industries.} The 49 value-weighted industry portfolios of the library of \citet{french2026}, daily and monthly, which build on the classification of \citet{fama1997}. The graph is not estimated from returns. It links each industry to its customers by shares of sales in the use tables of the \citet{bea2026}, two years old at the time of use. \citet{menzly2010} use the same type of table for customer and supplier industries.
\item \emph{Hourly stocks.} Returns inside hourly bars for current S\&P 500 members, without overnight moves \citep{trove2026}.
\item \emph{Development panels.} Daily prices of 20 S\&P stocks, 64 FTSE stocks and 1455 NASDAQ stocks from skfolio \citep{nicolini2025}. Results on these panels guided the design, so they do not count as independent tests.
\end{itemize}
The recipe is the same everywhere. Payoffs in return settings are returns minus trailing beta times the equal-weighted market, divided by trailing volatility and clipped at four. The state $x_t$ is an exponential average of past payoffs with a half-life of five periods, or one month for monthly data. There is one regime, $q=\gamma=0.9$, and a lag of one period between signal and payoff, except for monthly data. Graph and coefficients are re-estimated every 63 periods, or every year for monthly data, on rolling windows of at most 1008 periods, or 360 months. For crypto the window is 378 days, because contracts come and go. Except for industries the graph is a TMFG of correlations in the training window. All forecasts and backtests are out of sample. We set $\Sigma=I$ for scaled payoffs. Coefficients are pooled over out-of-sample periods. Standard errors are clustered by period \citep{petersen2009} and use the correction of \citet{newey1987} with 21 lags, or 6 for monthly data. The state regression looks one period ahead and has no execution lag, so $\hat d$ is close to a classical lead-lag coefficient and can include effects of asynchronous trading \citep{lo1990b}. The payoff regression has the lag. For volatility the payoff is a hypothetical claim on the deviation of log variance from its trailing mean, and we do not present it as a tradable strategy.

\subsection{Where reach is, and what a backtest could see}
\begin{figure}[t]
\centering\includegraphics[width=\linewidth]{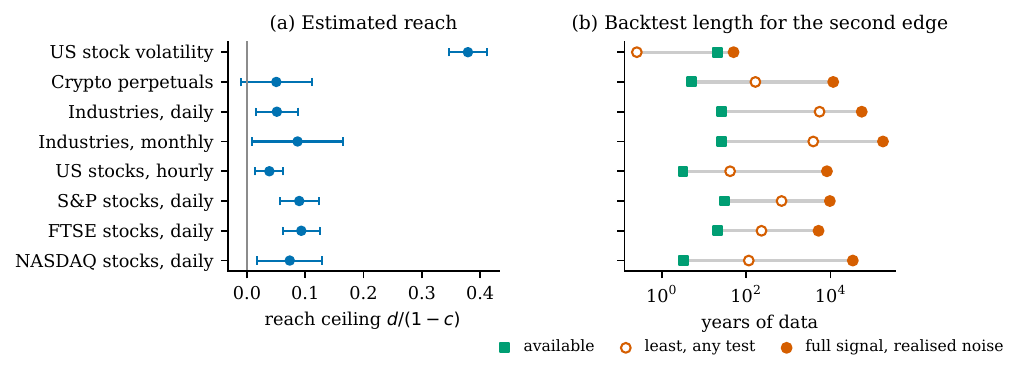}
\caption{Reach and backtest length. Panel (a) shows the ceiling with 95 percent intervals. Panel (b) compares the available sample with the length that a backtest of the second and later edges would need, as the least length for any strategy and for the comparison of full signals with realised noise.}
\label{fig:atlas}
\end{figure}

Table~\ref{tab:atlas} and Figure~\ref{fig:atlas} give the main empirical results. The propagation coefficient is significantly positive in seven of the eight settings, also after a Holm correction for eight tests \citep{holm1979}, although monthly industries pass only narrowly. In returns propagation is weak, with a ceiling $\bar\eta$ between $0.04$ and $0.09$. Pricing is a stricter test. The loading $\psi$ is significant for volatility, FTSE, S\&P and monthly industries, and the coefficient of the second edge is clearly significant only for volatility. For FTSE it is borderline with $t=2.0$. In returns we can thus say that shocks travel along the graph. We cannot say that their second step is priced.

A backtest could not have told us more. Paths beyond the first edge hold between $0.08$ and $0.41$ percent of modelled utility. By Theorem~\ref{thm:best}, any trading strategy would need at least ten times the available sample in every return setting. This number assumes $\omega=1$. We set $\Sigma=I$, while scaled residual returns are still correlated across assets, so realised noise is larger. With the noise that was actually realised, the comparison of the full with the truncated signal needs more than two hundred times the available data in every return setting, and the best experiment more than twenty times. The last two columns show realised $t$-statistics for the second and later edges. In returns none of them is above $1.4$, and the comparison of full signals is significantly negative for hourly stocks.

\begin{table}[t]
\centering\small\setlength{\tabcolsep}{3.6pt}
\caption{Reach, pricing and visibility in eight settings. $N$ is the median number of assets, $\ell_1$ the modelled percentage of utility beyond the first edge. The columns headed $t$ belong to the estimate on their left, and $t(\hat\varphi_2)$ tests the second edge through the product $\hat\psi\hat\eta$, which vanishes exactly when the coefficient does. ``Avail.''\ is the out-of-sample length in years, ``Any'' the least length for any strategy from \eqref{eq:zJ}, and ``Full'' the length for the comparison of full signals with modelled gain and realised noise, both at size five percent and power 80 percent. The last two columns are realised $t$-statistics for the second and later edges, for the comparison of full signals and for the best experiment.}\label{tab:atlas}
\resizebox{\linewidth}{!}{%
\begin{tabular}{lrc rr rr rrr r rrr rr}
\toprule
&&&\multicolumn{2}{c}{Propagation}&\multicolumn{2}{c}{Ceiling $\bar\eta$}&\multicolumn{3}{c}{Pricing}&&\multicolumn{3}{c}{Backtest years}&\multicolumn{2}{c}{Realised $t$}\\
\cmidrule(lr){4-5}\cmidrule(lr){6-7}\cmidrule(lr){8-10}\cmidrule(lr){12-14}\cmidrule(lr){15-16}
Setting&$N$&Sample&$\hat d$&$t$&Est.&s.e.&$\hat\psi$&$t$&$t(\hat\varphi_2)$&$\ell_1$&Avail.&Any&Full&Full&Best\\
\midrule
US stock volatility&427&2006--2026&$0.0199$&$26.6$&$0.379$&$0.016$&$0.0627$&$25.5$&$12.8$&$0.41$&$21$&$0.26$&$50$&$0.90$&$2.34$\\
Crypto perpetuals&100&2021--2026&$0.0072$&$1.6$&$0.050$&$0.031$&$0.0041$&$0.5$&$0.4$&$0.24$&$5.1$&$166$&$11{,}580$&$-0.21$&$-0.39$\\
Industries, daily&49&1999--2026&$0.0066$&$2.8$&$0.051$&$0.019$&$0.0065$&$1.3$&$0.9$&$0.10$&$27$&$5{,}503$&$54{,}862$&$1.11$&$-0.67$\\
Industries, monthly&49&1999--2026&$0.0426$&$2.3$&$0.087$&$0.040$&$0.0499$&$2.2$&$1.1$&$0.14$&$27$&$3{,}899$&$174{,}670$&$1.34$&$0.13$\\
US stocks, hourly&486&2023--2026&$0.0050$&$3.2$&$0.038$&$0.012$&$0.0049$&$1.6$&$1.1$&$0.18$&$3.2$&$42$&$8{,}218$&$-2.66$&$-1.30$\\
\midrule
S\&P stocks, daily&20&1992--2022&$0.0122$&$5.2$&$0.090$&$0.017$&$0.0100$&$2.2$&$1.6$&$0.29$&$31$&$692$&$9{,}646$&$0.12$&$-1.46$\\
FTSE stocks, daily&64&2002--2023&$0.0138$&$5.7$&$0.093$&$0.016$&$0.0111$&$2.8$&$2.0$&$0.35$&$21$&$232$&$5{,}202$&$0.23$&$-0.82$\\
NASDAQ stocks, daily&1455&2020--2023&$0.0102$&$2.6$&$0.073$&$0.028$&$0.0090$&$1.2$&$0.8$&$0.08$&$3.2$&$116$&$33{,}696$&$-0.17$&$-0.58$\\
\bottomrule
\end{tabular}}
\end{table}

Volatility differs in two ways. Its ceiling is $0.38$, about four times the largest value among returns, so further edges lose value more slowly. And its signal is far stronger. The share $\ell_1$ of utility beyond the first edge, $0.41$ percent, is close to the $0.35$ percent of the FTSE panel, but it is a share of a much larger total. The choice of the experiment is decisive here. The comparison of full signals would need 50 years with realised noise, more than twice the 21 that we have, and it yields $t=0.90$. The best experiment would need 12 years and yields $t=2.34$. So a backtest can see the second edge in volatility, but only if it is built for that purpose. Volatility is also the only setting in which the value of all edges together is within reach of a backtest. The required length is $1.4$ years, and the realised $t$-statistic is $7.2$.

\subsection{Is the bound respected?}
\begin{figure}[t]
\centering\includegraphics[width=.66\linewidth]{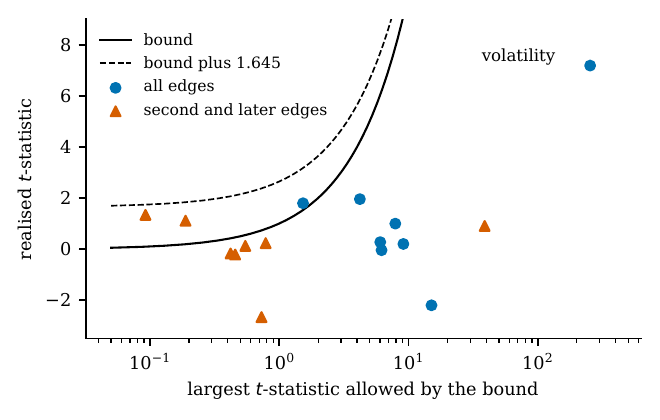}
\caption{Realised and permitted $t$-statistics of utility differences in eight settings. The horizontal axis is $\sqrt T$ times the first bound in \eqref{eq:snr}.}
\label{fig:bound}
\end{figure}

Theorem~\ref{thm:detect} makes a prediction that can fail. The realised $t$-statistic of a utility difference should not exceed the bound by more than sampling error. Our protocol counts a violation when the excess is above $1.645$. The bound here assumes $\omega=1$. Figure~\ref{fig:bound} plots all sixteen comparisons, for the value of all edges and for the value of the second and later edges. There is no violation, neither among the ten comparisons in the test settings nor among the six in the development panels. The realised values usually lie far below the bound, so this is a check of consistency and not a sharp test. Part of the distance is slack in the bound, and part comes from fitted models that overstate their own gains, as is common for predictors in finance \citep{welch2008,mclean2016}. For the value of all edges the realised gain is significantly below the modelled one for volatility and for hourly stocks. One technical condition deserves mention. The nonnegative autocorrelations required in part (iii) hold in all cases except the second-edge comparison for monthly industries. There part (ii) applies and gives a weaker bound, under which about a thousand years would still be required.

\subsection{Where the network pays}\label{sec:vol}
The protocol splits each out-of-sample period in two halves. A setting enters the second half only if it passes in the first. Table~\ref{tab:fore} reports both halves for all settings. With rolling windows such tests compare forecasting methods and not population models \citep{giacomini2006}. The smaller model is nested in the larger one, which tilts squared errors against the larger \citep{clark2007}. We make no correction for this. Relabelling the vertices of a graph is a standard way to test for the effect of its structure \citep{krackhardt1988}.

\begin{table}[t]
\centering\small\setlength{\tabcolsep}{3.4pt}
\caption{Out-of-sample forecast gains. Gains are reductions in mean squared error in percent, and $t_1$ and $t_2$ are statistics of \citet{diebold1995} with Newey-West errors for the first and second half. The placebo $p$-value compares the one-step gain with 200 relabelled graphs and counts the estimated graph as one of them \citep{phipson2010}. Medium and long horizons are 5 and 21 periods, or 3 and 12 months. The long horizon is a secondary analysis. All horizons are counted after the execution lag.}\label{tab:fore}
\resizebox{\linewidth}{!}{%
\begin{tabular}{l rrrr rrr rrr}
\toprule
&\multicolumn{4}{c}{Network against own history}&\multicolumn{6}{c}{All paths against one edge}\\
\cmidrule(lr){2-5}\cmidrule(lr){6-11}
&\multicolumn{4}{c}{One step}&\multicolumn{3}{c}{Medium horizon}&\multicolumn{3}{c}{Long horizon}\\
\cmidrule(lr){2-5}\cmidrule(lr){6-8}\cmidrule(lr){9-11}
Setting&Gain&$t_1$&$t_2$&Placebo&Gain&$t_1$&$t_2$&Gain&$t_1$&$t_2$\\
\midrule
US stock volatility&$0.232$&$8.57$&$4.03$&$0.005$&$-0.012$&$-0.77$&$-2.99$&$0.124$&$4.20$&$2.98$\\
Crypto perpetuals&$-0.014$&$-0.08$&$-1.33$&$0.856$&$-0.001$&$-0.92$&$-0.37$&$0.000$&$0.50$&$0.30$\\
Industries, daily&$-0.002$&$0.46$&$-1.47$&$0.507$&$0.000$&$1.57$&$0.18$&$0.000$&$-0.28$&$1.82$\\
Industries, monthly&$0.040$&$0.53$&$0.59$&$0.005$&$0.003$&$-0.13$&$2.71$&$0.000$&$-0.51$&$0.19$\\
US stocks, hourly&$-0.001$&$2.13$&$-2.88$&$0.975$&$0.000$&$-0.94$&$-1.66$&$0.000$&$-0.07$&$-1.30$\\
\midrule
S\&P stocks, daily&$-0.013$&$-0.08$&$-2.59$&$0.950$&$0.000$&$0.90$&$-0.53$&$0.000$&$-0.05$&$0.80$\\
FTSE stocks, daily&$0.003$&$1.32$&$-0.71$&$0.005$&$0.000$&$1.23$&$-1.35$&$0.000$&$0.98$&$-2.37$\\
NASDAQ stocks, daily&$-0.002$&$-0.76$&$0.05$&$1.000$&$0.000$&$0.54$&$1.21$&$0.000$&$-3.37$&$-0.08$\\
\bottomrule
\end{tabular}}
\end{table}

\paragraph{The network helps to forecast volatility.} The gain over own history has $t=8.57$ in the first half and $t=4.03$ in the second, which survives the Holm correction by a wide margin. The estimated graph beats all 200 relabelled graphs, and the best of these reaches less than one hundredth of its gain. The effect is small in absolute terms. The share of variation that is explained at one step rises from $5.84$ to $6.05$ percent.

\paragraph{A stricter benchmark.} The planned benchmark is a single exponential average, which is weak for volatility. We therefore added regressions on daily, weekly and monthly averages, as in the heterogeneous autoregressive (HAR) model of \citet{corsi2009}, with and without the same averages over neighbours. Pooling such regressions across assets follows \citet{bollerslev2018}, and adding neighbour averages follows \citet{zhang2025}. This check was not part of the design and is exploratory. Table~\ref{tab:har} shows that the one-day gain survives in both halves. Residual volatilities of stocks share a strong common factor \citep{herskovic2016}. The gain also survives when this factor is removed with trailing betas and not only by subtracting the mean, so a common factor with unequal loadings does not explain it. At longer horizons the gain is present at most in the first half.

\paragraph{Sectors.} Graphs built from correlations tend to join firms of the same sector \citep{mantegna1999,tumminello2005}. We therefore add the average of the three HAR terms over all other firms of the sector. Sector averages alone improve on HAR by $0.196$ percent, almost as much as the network. Added to them, the network still gains $0.064$ percent, with $t=4.62$ and $3.03$ in the two halves, and it beats all 100 graphs that are relabelled within sectors. About seventy percent of the network gain is thus a sector effect, and the rest is not.

\paragraph{Depth in volatility.} The planned test of depth, at five days, fails. Within the network model all paths do beat one edge at 21 days in both halves (Table~\ref{tab:fore}). We do not read this as evidence for depth, because the effect disappears when the benchmark is the HAR model. A separate loading for two-edge walks does improve one-day forecasts in both halves, with a gain of about one eighth of that of the first edge. It remains significant when sector averages are included ($t=3.1$). Since these findings are exploratory, they need a test on other data.

\begin{table}[t]
\centering\small
\caption{Volatility forecasts against the HAR benchmark, exploratory. Gains are reductions in mean squared error in percent, and $t_1$ and $t_2$ refer to the first and second half. The second edge enters as averages over walks of length two without return to the start.}\label{tab:har}
\begin{tabular}{l rrr rrr rrr}
\toprule
&\multicolumn{3}{c}{1 day}&\multicolumn{3}{c}{5 days}&\multicolumn{3}{c}{21 days}\\
\cmidrule(lr){2-4}\cmidrule(lr){5-7}\cmidrule(lr){8-10}
&Gain&$t_1$&$t_2$&Gain&$t_1$&$t_2$&Gain&$t_1$&$t_2$\\
\midrule
\multicolumn{10}{l}{\emph{Cross-section mean removed}}\\
Network against HAR&$0.211$&$7.81$&$3.80$&$0.138$&$4.95$&$1.57$&$0.045$&$2.21$&$-1.04$\\
Second edge against first&$0.027$&$4.95$&$3.35$&$0.019$&$3.16$&$1.72$&$0.004$&$1.41$&$-0.82$\\
\multicolumn{10}{l}{\emph{Common factor removed with trailing betas}}\\
Network against HAR&$0.161$&$6.79$&$3.04$&$0.082$&$4.16$&$1.05$&$0.002$&$0.87$&$-1.20$\\
Second edge against first&$0.019$&$3.92$&$2.25$&$0.011$&$1.92$&$1.61$&$-0.004$&$-0.97$&$-0.55$\\
\bottomrule
\end{tabular}
\end{table}

\begin{figure}[t]
\centering\includegraphics[width=\linewidth]{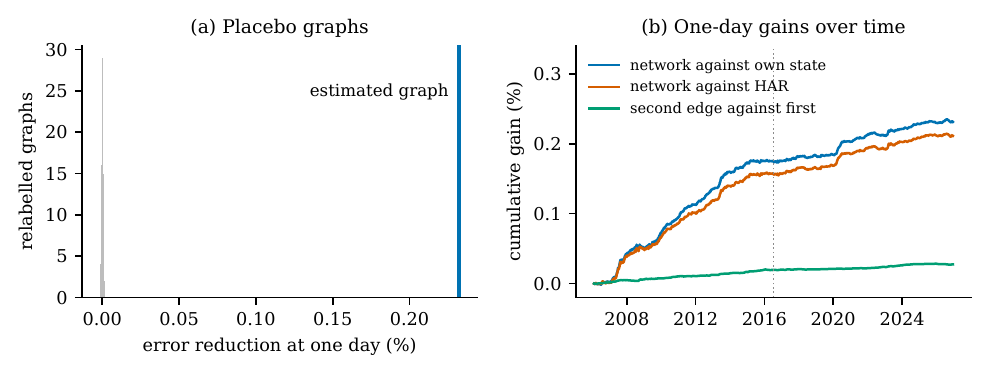}
\caption{Volatility forecasts. Panel (a) compares the one-day gain over own history with 200 relabelled graphs. Panel (b) accumulates one-day gains over time in percent of the mean squared error of the smaller model. The dotted line separates the two halves.}
\label{fig:vol}
\end{figure}

\subsection{Confirmation in six other markets}\label{sec:conf}
We fixed the design of this stage before we downloaded any price of the following markets. It covers members of the main indices of Canada, Australia, Hong Kong, India, the United Kingdom and continental Europe, where the last panel pools the DAX, STOXX 50, SMI, OMX and BEL 20. Except for returns of 64 British firms in the development panels, none of these data enter any other part of the paper. The recipe is the one for US volatility. There are three one-sided tests at one day, each on the average of the six daily loss differences and with a Holm correction. The network must improve on HAR, two-edge walks must improve on the network, and the network must improve on HAR with sector averages.

\begin{table}[t]
\centering\small
\caption{Confirmation with volatility in six other markets. Gains are reductions in mean squared error in percent at one day, with Newey-West $t$-statistics. The placebo $p$-value compares the gain beyond sectors with 200 graphs relabelled within sectors, or 100 for the United States. ``Members'' uses a stock only after the date on which it entered the index. The US rows are the exploratory results that motivated the test.}\label{tab:conf}
\begin{tabular}{l r rr rr rr r}
\toprule
&&\multicolumn{2}{c}{Network}&\multicolumn{2}{c}{Second edge}&\multicolumn{3}{c}{Network beyond sectors}\\
\cmidrule(lr){3-4}\cmidrule(lr){5-6}\cmidrule(lr){7-9}
Panel&$N$&Gain&$t$&Gain&$t$&Gain&$t$&Placebo\\
\midrule
United States, all&427&$0.211$&$8.35$&$0.027$&$5.55$&$0.064$&$5.46$&$0.010$\\
United States, members&314&$0.259$&$8.97$&$0.026$&$5.02$&$0.081$&$6.24$&\\
\midrule
Canada&136&$0.077$&$2.87$&$0.004$&$1.06$&$0.008$&$0.42$&$0.005$\\
Australia&108&$0.013$&$0.49$&$0.017$&$4.08$&$-0.038$&$-1.71$&$1.000$\\
Hong Kong&56&$0.045$&$1.47$&$0.007$&$0.99$&$-0.007$&$-0.25$&$0.488$\\
India&44&$0.047$&$1.73$&$0.003$&$0.37$&$0.032$&$1.17$&$0.005$\\
United Kingdom&88&$0.115$&$3.92$&$0.007$&$1.48$&$0.049$&$2.09$&$0.005$\\
Continental Europe&118&$0.156$&$5.74$&$0.010$&$2.25$&$0.093$&$4.34$&$0.005$\\
\midrule
Six markets pooled&&$0.076$&$5.74$&$0.008$&$3.24$&$0.024$&$2.18$&\\
\bottomrule
\end{tabular}
\end{table}

Table~\ref{tab:conf} shows that all three hypotheses are confirmed. The pooled $t$-statistics are $5.74$, $3.24$ and $2.18$, with adjusted $p$-values below $0.001$, of $0.001$ and of $0.014$. The gains are smaller than in the United States, and they differ across markets. The network helps clearly in Canada, the United Kingdom and continental Europe. In Australia the second edge is significant while the first is not. Beyond sectors the gain is significant only in the United Kingdom and continental Europe, and it is negative in Australia and Hong Kong. The second edge is worth about a hundredth of a percent of the error. It is a statistical fact about how volatility spreads and of little practical use. This fits the finding of \citet{zhang2025} that two-hop neighbours give no clear advantage in a panel of 27 stocks, where so small an effect would be hard to see.

\paragraph{Intraday variance.} Hourly bars allow a check with realised variance \citep{andersen2003} instead of the daily range, but only for 428 days from April 2025. We find no network gain in this window ($t=-0.03$). The range-based measure shows none over the same period either ($t=0.35$), so the short sample does not separate the two measures. The gain may also have become weaker, which Figure~\ref{fig:vol} does not rule out.

\subsection{Other settings}
 The estimated graph also beats all relabelled graphs for monthly industries, where it is built from trade flows and not from returns, and for the FTSE panel. In both cases the gain over own history is not significant. The placebo suggests that these graphs hold information about returns. It does not show that the information is large enough to use. In the remaining five settings the placebo test finds nothing.

\subsection{Limits of the evidence}\label{sec:limits}
The return signals are not a trading strategy. That signals with high turnover often fail after costs is well documented \citep{novymarx2016}. At a cost of 10 basis points per unit of turnover the highest net $t$-statistic of the full signal is $2.29$, for monthly industries, and it does not survive a correction for the seven return settings. For the development panels the primary hypothesis, also fixed in advance, was that the net Sharpe ratio with all paths exceeds that with own history. It is not supported, and the smallest $p$-value is $0.10$. Appendix~\ref{app:trade} contains all these results. Among the test settings, only volatility passes the first planned test, and none passes the second. Hourly stocks enter the confirmation half with $t=2.13$ and fail there. The hourly source contains wrong time stamps for about two years, which create a spurious gross Sharpe ratio near 13. We repaired them and verified the result against daily prices. The pricing tests, the realised noise, the best experiment, and the HAR and sector controls for the United States were not part of the design and are exploratory. The confirmation in six markets is not. All stock panels contain current index members only, so firms that failed or were taken over are missing. Such survivorship can bias measured performance \citep{brown1992}. Industry portfolios and crypto contracts do not have this problem, and they lead to the same conclusion for returns. For US volatility the gain does not fall when a stock is used only after it entered the index (Table~\ref{tab:conf}). This removes the bias from including future winners, and not the one from missing failures. A database with delisted firms would be needed for that.

\section{Discussion}\label{sec:disc}
\paragraph{Reading the evidence.} The bound changes how a null result should be read. When a study finds no gain from the second neighbour in a trading comparison, the comparison may have had no power to find one. The reverse also holds. A large and significant gain from distant links in returns, as in \citet{ali2020} or \citet{wu2027}, is hard to explain by iteration of a weak first edge. The low-coverage stocks of \citet{ali2020} are a case in point, since their second-level links are stronger than the direct ones. In our framework it points to a separate channel, such as a type of link that investors overlook, and the natural next step is to give that channel its own coefficient.

\paragraph{Beyond networks.} Theorems~\ref{thm:detect} and~\ref{thm:best} use the network only to define the truncated signal. The proof applies to the optimal signal and any approximation of it, under quadratic costs. Dropping a predictor, shortening a lag structure or pruning a neural network are other examples. In each case \eqref{eq:best} gives the best experiment, which is to trade the part of the next-period forecast that the approximation leaves out. In each case a refinement worth one percent of utility is hard to see in a backtest of realistic length unless the signal is very strong, and forecasts or coefficients are the better evidence.

\paragraph{Limitations.} The theorem assumes quadratic costs and compares risk- and cost-adjusted performance. It does not bound a comparison of raw profits, which can differ to first order when one signal simply takes more risk. The noise term leaves out fluctuations of the predictable gain, which are of higher order. We use $\Sigma=I$ as risk matrix in the applications. Modelled gains tend to be too large, which makes required samples look too short. The coefficient route assumes that depth comes from iteration, and it does not deliver significance in most return settings either. Reach depends on how the state is smoothed, so ceilings should be compared only for the same half-life. It has been estimated for undirected correlation graphs and for one trade network, and other links may have more of it.

\section{Conclusion}\label{sec:conc}
Whether indirect links pay is a question that a backtest can answer only when the gain is large relative to the noise. The signal-to-noise ratio is bounded by the square root of the utility at stake, each further edge raises the minimum sample by the inverse square of the reach, and no trading strategy escapes this rate. Coefficients face a milder trade-off, because they test propagation and pricing one at a time. In seven return settings they show propagation in most cases, and no clear pricing of the second edge. The backtests could not have shown it either way. In volatility both parts are significant, and the gain in one-day forecasts is confirmed in pooled data from six other markets. It is small, and most of it reflects sectors. We recommend to test the coefficients first, to compute the required sample before a backtest is run, and to run the experiment that is best for the question.

\paragraph{Data and code.} All data are publicly available, some of them for non-commercial use only. Sector labels and the hourly and daily stock files come from \citet{trove2026} and the crypto files from \citet{klines2026}. Dates of index entry come from \citet{sp500list2026}. The code, the protocols, the log of deviations and all result files are available from the author on request.

\paragraph{Use of generative AI.} Claude, a generative AI model by Anthropic, was used for the literature search, to assist with the derivations, to streamline the coding and to draft some parts of the text. The author has reviewed the content and takes full responsibility for it.

\appendix
\section{Contraction of the lifted graph}\label{app:cch}
Computing $y_t$ requires the solution $z=(I-\gamma B)^{-1}\xi_t$ of a system with $KN$ unknowns. We obtain it by contraction. The construction works for two algebras at once.

\subsection{Algebra}
Let $A=\gamma B$, stored as $K\times K$ blocks $A_{uv}$, where $A_{uv}$ carries arcs from asset $v$ to asset $u$. We consider the \emph{sum algebra} $(+,\times)$ on $\R$ with $\sum\abs{\cdot}$ convergent, and the \emph{best-path algebra} $(\max,\times)$ on $[0,\infty)$. We write $\oplus$ for the additive operation. The star $A^*=I\oplus A\oplus A^2\oplus\cdots$ collects all walks \citep{carre1971,lehmann1977}. In the sum algebra $A^*=(I-A)^{-1}$. In the best-path algebra $A^*_{ij}$ is the largest product along any walk. Taking $-\log$ turns the latter into a shortest-path problem, which is the setting of the original hierarchies of \citet{geisberger2012}.

Contraction of asset $v$ is one step of block elimination \citep{tarjan1981}. It replaces, for all remaining $u,w$,
\begin{equation}\label{eq:contract}
A_{wu}\leftarrow A_{wu}\oplus A_{wv}A_{vv}^*A_{vu} .
\end{equation}
If $u$ and $w$ were not adjacent this creates a shortcut. Given an order of the assets, let $\mathcal{U}(v)$ be the neighbours of $v$ that are contracted later, including those created by shortcuts. Algorithm~\ref{alg:cch} splits the work into three phases, as in \citet{dibbelt2016}.

\begin{algorithm}[!ht]
\caption{Three-phase contraction for path sums}\label{alg:cch}
\begin{algorithmic}[1]
\Statex \textbf{Topology} (graph $G$, order)
\For{$v$ in order} make all pairs in $\mathcal{U}(v)$ adjacent \EndFor
\Statex \textbf{Customisation} (weights $A=\gamma B$)
\For{$v$ in order}
\State $S_v\gets A_{vv}^*$
\For{$u,w\in\mathcal{U}(v)$} $A_{wu}\gets A_{wu}\oplus A_{wv}S_vA_{vu}$ \EndFor
\EndFor
\Statex \textbf{Query} (right-hand side $\xi$)
\State $z\gets\xi$
\For{$v$ in order} \textbf{for} $u\in\mathcal{U}(v)$ \textbf{do} $z_u\gets z_u\oplus A_{uv}S_vz_v$ \Comment{upward sweep}
\EndFor
\For{$v$ in reverse order} $z_v\gets S_v\big(z_v\oplus\bigoplus_{u\in\mathcal{U}(v)}A_{vu}z_u\big)$ \Comment{downward sweep}
\EndFor
\State \Return $z$
\end{algorithmic}
\end{algorithm}

Exactness of elimination in such algebras is known \citep{lehmann1977,tarjan1981}. The new part of the next theorem is the statement on regime beliefs. We give a proof in terms of walks, in the spirit of \citet{malioutov2006}, that covers both algebras.

\begin{theorem}[Exactness and invariance]\label{thm:cch}
Let $\rho(\abs{A})<1$. For every contraction order, all stars in Algorithm~\ref{alg:cch} exist and the query returns $z=A^*\xi$, in the sum algebra for real $A,\xi$ and in the best-path algebra for nonnegative $A,\xi$. The topology phase depends only on $G$. Customisation depends only on $(G,\gamma,P,\Phi_1,\dots,\Phi_K)$. The pair $(p_t,x_t)$ enters only the query.
\end{theorem}
\begin{proof}
Consider the first contracted asset $v$. Every walk between remaining assets is, in a unique way, a sequence of arcs between remaining assets and maximal excursions $u\to v\to\cdots\to v\to w$ that stay inside the block of $v$. The combined weight of all excursions from $u$ to $w$ is $A_{wv}A_{vv}^*A_{vu}$. Hence \eqref{eq:contract} preserves the combined weight of all walks between remaining assets. In the sum algebra regrouping is allowed because $\rho(\abs{A})<1$ makes the family of walk weights absolutely summable. In the best-path algebra the supremum is finite because $\sup$ is bounded by the sum. The contracted matrix $A'$ satisfies $\abs{A'}\le\abs{A}'$ entrywise, where $\abs{A}'$ is the contraction of $\abs{A}$, and the walk sums of $\abs{A}'$ are walk sums of $\abs{A}$, so they are finite and $\rho(\abs{A'})<1$. All later stars exist by induction.

For the query, split the walks that end in a remaining asset $u$ by whether they start in $v$. Those that start in $v$ must leave $v$, and their combined contribution is that of a source $A_{uv}S_v\xi_v$ placed at $u$. This is the upward step. After it, the reduced problem on the remaining assets has the same solution as the original one. A walk that ends in $v$ either never leaves the block of $v$, which contributes $S_v\xi_v$, or enters $v$ for the last time from some remaining $u$, which contributes $S_vA_{vu}z_u$ with $z_u$ already final. Together with the fact that $A_{vu}$ is zero unless $u\in\mathcal{U}(v)$ this is the downward step. Induction over the order completes the proof. The dependence statements can be read off the algorithm.
\end{proof}

The last statement matters for changing markets. Regime beliefs $p_t$ move every day, but they are part of the right-hand side. A hierarchy built for one belief is valid for all beliefs. This would fail if beliefs were first averaged into one expected graph and the graph were then contracted, since the weights would change with every update.

Classical hierarchies avoid many shortcuts by a witness search \citep{geisberger2012}. If another path from $u$ to $w$ is at least as good, the shortcut is dropped. That step does not carry over.

\begin{proposition}[No witnesses for sums]\label{prop:witness}
Let $A\ge0$ in the sum algebra with $\rho(A)<1$, and suppose that an update $\sigma=A_{wv}A^*_{vv}A_{vu}$ with a positive entry is omitted. Then the computed walk sum from $u$ to $w$ is strictly smaller than the true one for some pair of regimes, whatever other paths exist between $u$ and $w$. In the best-path algebra the omission is harmless whenever a remaining path dominates $\sigma$ entrywise.
\end{proposition}
\begin{proof}
The omitted entry is the total weight of a nonempty set of walks from $u$ to $w$ that no other update represents. In the sum algebra the computed value is the true value minus at least that positive weight. In the best-path algebra $\max(\tau,\sigma)=\tau$ if $\tau\ge\sigma$, and products of nonnegative numbers preserve the order.
\end{proof}
The hierarchy for forecasting is therefore of the customisable type by necessity. The number of shortcuts is governed by the graph and the order alone.

\subsection{Graphs that need no shortcuts}
Road networks have small separators, which is why customisable hierarchies work there \citep{dibbelt2016}. Correlation graphs in general do not, and shortcuts can multiply. One popular family is an exception. The triangulated maximally filtered graph (TMFG) of \citet{massara2017} starts from four assets and inserts every other asset into a triangular face, joining it to the three corners. It is a fast alternative to the planar filter of \citet{tumminello2005}.

\begin{proposition}[TMFG]\label{thm:tmfg}
Let $G$ be a TMFG on $N\ge4$ assets and contract the assets in the reverse of the order of insertion. Then no shortcut is created and $\abs{\mathcal{U}(v)}\le3$ for all $v$. The hierarchy has $3N-6$ asset pairs. Customisation takes $O(NK^3)$ operations and a query takes $O(NK^2)$ operations, and storage is $O(NK^2)$.
\end{proposition}
\begin{proof}
When an asset is contracted, all assets inserted after it are already gone, so its remaining neighbours are the three corners of the face into which it was inserted, or fewer for the four initial assets. The corners of a face are pairwise adjacent, and so are the initial four. All updates \eqref{eq:contract} fall on existing pairs. The initial four assets contribute six pairs and each later asset three, which gives $6+3(N-4)=3N-6$. Each asset requires one star of a $K\times K$ block and at most twelve products of such blocks in customisation, and at most six matrix-vector products and two star applications in a query.
\end{proof}
Chordality of the TMFG is known and is the basis of the sparse precision estimator of \citet{barfuss2016}. Proposition~\ref{thm:tmfg} is a direct consequence of it and of \citet{rose1976}. It records that a common filter for equity networks is also one on which all propagation paths can be summed at linear cost.

\begin{remark}
If the network model \eqref{eq:nar} holds with one matrix $W$ for all regimes, then \eqref{eq:edges} offers a cheaper route when few terms suffice. The contraction makes no use of \eqref{eq:nar}. It applies to any $\Phi_l$ supported on $G$, including coefficients that vary by edge and regime, and its cost does not depend on $\gamma$ or on how slowly the series converges.
\end{remark}

\section{Simulations of the loss formula and of run time}\label{app:sim}
We simulate the model with $N=100$ assets on a TMFG and $K=2$ regimes with transition probabilities $P_{12}=0.03$ and $P_{21}=0.06$. The \emph{weak} design has $a=(-0.030,-0.035)$, $b=(0.018,0.020)$, $c=(0.86,0.85)$ and $d=(0.011,0.022)$. The \emph{strong} design has $a=b=(0.03,0.03)$, $c=(0.35,0.30)$ and $d=(0.45,0.62)$. We take $\Sigma=I$, $\kappa=1$, $\delta\to1$ and paths of $60{,}000$ days. Table~\ref{tab:ident} shows that the simulated utility losses agree with Theorem~\ref{thm:cost}. A signal that keeps only the best path between two vertices, as in route planning, loses 16 percent of utility at $\lambda=10$ in the strong design. All paths with a single edge lose 9 percent in the same run.

\begin{table}[t]
\centering\small
\caption{Utility loss in percent when the signal keeps at most $J$ edges. ``Sim.'' is the loss of the simulated policy and ``Pred.'' is the right-hand side of \eqref{eq:loss}.}\label{tab:ident}
\begin{tabular}{lrr rr rr rr}
\toprule
&&&\multicolumn{2}{c}{$J=0$}&\multicolumn{2}{c}{$J=1$}&\multicolumn{2}{c}{$J=2$}\\
\cmidrule(lr){4-5}\cmidrule(lr){6-7}\cmidrule(lr){8-9}
Design&$\lambda$&$q$&Sim.&Pred.&Sim.&Pred.&Sim.&Pred.\\
\midrule
weak&0.1&$0.084$&$7.89$&$7.89$&$0.00$&$0.00$&$0.00$&$0.00$\\
weak&1&$0.382$&$7.76$&$7.76$&$0.00$&$0.00$&$0.00$&$0.00$\\
weak&10&$0.730$&$7.39$&$7.40$&$0.00$&$0.00$&$0.00$&$0.00$\\
weak&100&$0.905$&$6.84$&$6.86$&$0.01$&$0.01$&$0.00$&$0.00$\\
weak&1000&$0.969$&$6.41$&$6.43$&$0.02$&$0.02$&$0.00$&$0.00$\\
strong&0.1&$0.084$&$21.47$&$21.47$&$0.03$&$0.03$&$0.00$&$0.00$\\
strong&1&$0.382$&$30.24$&$30.27$&$1.04$&$1.06$&$0.05$&$0.05$\\
strong&10&$0.730$&$48.10$&$48.23$&$9.50$&$9.64$&$2.30$&$2.39$\\
strong&100&$0.905$&$63.44$&$63.69$&$25.13$&$25.54$&$11.29$&$11.66$\\
strong&1000&$0.969$&$71.18$&$71.33$&$36.29$&$36.57$&$20.32$&$20.62$\\
\bottomrule
\end{tabular}
\end{table}

Table~\ref{tab:scaling} reports median run times on one core for random triangulations. All phases scale linearly. The comparisons involve different implementations and should be read as orders of magnitude. For $100$ assets a precomputed dense inverse is fastest, and no hierarchy is needed.

\begin{table}[t]
\centering\small
\caption{Median run time in milliseconds, two regimes, one core. Topology and customisation are run when the graph or the coefficients change. The query is run for each new signal.}\label{tab:scaling}
\setlength{\tabcolsep}{5pt}
\begin{tabular}{rr rrr rr r rr}
\toprule
&&\multicolumn{3}{c}{Contraction}&\multicolumn{2}{c}{Sparse LU}&Power&\multicolumn{2}{c}{Dense}\\
\cmidrule(lr){3-5}\cmidrule(lr){6-7}\cmidrule(lr){8-8}\cmidrule(lr){9-10}
$N$&Edges&Topol.&Custom.&Query&Factor&Solve&series&Invert&Multiply\\
\midrule
100&294&$0.04$&$0.04$&$0.013$&$0.25$&$0.014$&$0.55$&$1.4$&$0.004$\\
300&894&$0.10$&$0.09$&$0.033$&$0.88$&$0.040$&$1.05$&$20.6$&$0.121$\\
1000&2994&$0.38$&$0.32$&$0.097$&$3.02$&$0.144$&$2.52$&$395.7$&$1.114$\\
3000&8994&$0.84$&$1.00$&$0.296$&$11.89$&$0.527$&$7.81$&$8078.8$&$27.357$\\
10000&29994&$2.70$&$3.53$&$0.983$&$43.57$&$1.806$&$29.86$&&\\
30000&89994&$8.77$&$12.32$&$2.866$&$241.50$&$5.917$&$88.06$&&\\
\bottomrule
\end{tabular}
\end{table}

\section{Trading results}\label{app:trade}
\paragraph{Return settings, common design.} Table~\ref{tab:trade} reports portfolios for the seven return settings. The target is the signal divided by volatility, made orthogonal to a constant and to beta and scaled to unit gross exposure. Positions follow $w_t=0.9\,w_{t-1}+0.1\,\text{target}_t$. Payoffs are residual returns without clipping. Funding payments of perpetual futures are not included. For hourly stocks the signal loses money after costs in every version.

\begin{table}[t]
\centering\small
\caption{Out-of-sample portfolios in the return settings. SR is the annualised Sharpe ratio, $t$ is a Newey-West statistic, net figures include 10 basis points per unit of turnover, and the last column is the break-even cost in basis points.}\label{tab:trade}
\begin{tabular}{ll rr rr r}
\toprule
Setting&Signal&SR gross&$t$&SR net&$t$&Break-even\\
\midrule
Crypto perpetuals&Own history&$0.41$&$1.11$&$0.11$&$0.29$&$13.5$\\
&All paths&$0.50$&$1.25$&$0.16$&$0.40$&$14.7$\\
Industries, daily&Own history&$-0.10$&$-0.53$&$-0.80$&$-4.47$&$-1.4$\\
&All paths&$0.12$&$0.65$&$-0.62$&$-3.45$&$1.6$\\
Industries, monthly&Own history&$0.41$&$2.31$&$0.35$&$1.99$&$72.1$\\
&All paths&$0.48$&$2.61$&$0.42$&$2.29$&$83.7$\\
US stocks, hourly&Own history&$0.53$&$0.92$&$-5.04$&$-8.62$&$1.0$\\
&All paths&$0.20$&$0.35$&$-5.16$&$-8.87$&$0.4$\\
S\&P stocks, daily&Own history&$0.35$&$2.05$&$-0.02$&$-0.13$&$9.4$\\
&All paths&$0.45$&$2.47$&$0.03$&$0.15$&$10.7$\\
FTSE stocks, daily&Own history&$0.71$&$3.30$&$0.26$&$1.19$&$15.6$\\
&All paths&$0.82$&$3.87$&$0.37$&$1.76$&$18.3$\\
NASDAQ stocks, daily&Own history&$0.33$&$0.69$&$-0.06$&$-0.12$&$8.5$\\
&All paths&$0.82$&$1.30$&$0.09$&$0.14$&$11.2$\\
\bottomrule
\end{tabular}
\end{table}

\paragraph{Development panels, Sharpe ratio comparisons.} This comparison uses two regimes, a window that grows from 378 to 1008 days and then rolls, raw returns and the same portfolio rule. Table~\ref{tab:pairs} contains the formal comparisons with a stationary bootstrap \citep{politis1994}. The row for all paths minus own history at 10 basis points is the primary test. After costs of 10 basis points no strategy in this comparison has a $t$-statistic above two. The largest is $1.92$ for the FTSE panel. Samples and rules differ from Table~\ref{tab:trade}, so the numbers are not identical.

\begin{table}[t]
\centering\footnotesize\setlength{\tabcolsep}{3pt}
\caption{Development panels. Differences in annualised Sharpe ratios with 95 percent intervals and two-sided $p$-values.}\label{tab:pairs}
\resizebox{\linewidth}{!}{%
\begin{tabular}{l r rrr rrr rrr}
\toprule
&Cost&\multicolumn{3}{c}{S\&P (20)}&\multicolumn{3}{c}{FTSE (64)}&\multicolumn{3}{c}{NASDAQ (1455)}\\
\cmidrule(lr){3-5}\cmidrule(lr){6-8}\cmidrule(lr){9-11}
Comparison&(bp)&Diff.&Interval&$p$&Diff.&Interval&$p$&Diff.&Interval&$p$\\
\midrule
All paths minus own history&0&$0.093$&[$-0.15$, $0.34$]&$0.47$&$0.163$&[$-0.11$, $0.55$]&$0.22$&$0.139$&[$-0.53$, $0.85$]&$0.72$\\
&10&$0.056$&[$-0.18$, $0.30$]&$0.65$&$0.215$&[$-0.04$, $0.50$]&$0.10$&$0.004$&[$-0.72$, $0.66$]&$0.94$\\
All paths minus one edge&0&$0.006$&[$-0.01$, $0.02$]&$0.47$&$-0.007$&[$-0.03$, $0.02$]&$0.63$&$0.015$&[$-0.03$, $0.07$]&$0.51$\\
&10&$0.005$&[$-0.01$, $0.02$]&$0.51$&$-0.004$&[$-0.03$, $0.02$]&$0.78$&$0.005$&[$-0.04$, $0.05$]&$0.84$\\
All paths minus next day only&0&$0.037$&[$0.00$, $0.08$]&$0.07$&$-0.015$&[$-0.05$, $0.00$]&$0.12$&$0.022$&[$-0.03$, $0.08$]&$0.34$\\
&10&$0.038$&[$0.00$, $0.08$]&$0.05$&$-0.010$&[$-0.04$, $0.01$]&$0.31$&$0.028$&[$-0.02$, $0.08$]&$0.23$\\
Two regimes minus one regime&0&$-0.091$&[$-0.32$, $0.14$]&$0.45$&$0.025$&[$-0.04$, $0.12$]&$0.44$&$-0.181$&[$-0.57$, $0.13$]&$0.24$\\
&10&$-0.095$&[$-0.32$, $0.13$]&$0.42$&$0.018$&[$-0.05$, $0.10$]&$0.60$&$-0.151$&[$-0.52$, $0.17$]&$0.33$\\
\bottomrule
\end{tabular}}
\end{table}

\end{document}